# The Mass-ratio–Fill-out Plane of Short-period Contact Binaries: Subtype Segregation and Its Evolutionary Interpretation

Xu-Zhi Li[1,2,3] and Miao Feng[4]

[1] School of Physics and Astronomy, Anqing Normal University, Anqing 246133, People's Republic of China; lixuzhi@ustc.edu.cn, lixuzhi@aqnu.edu.cn
[2] Institute of Astronomy and Astrophysics, Anqing Normal University, Anqing 246133, People's Republic of China
[3] State Key Laboratory of Radio Astronomy and Technology, National Astronomical Observatories, CAS People's Republic of China
[4] School of Mathematics and Statistics, Anqing Normal University, Anqing 246133, People's Republic of China

## Abstract

W Ursae Majoris contact binaries are the dominant short-period eclipsing systems and the main channel for binary mergers. Using 11,110 light-curve solutions from our previous survey, we show that the two photometric subtypes are segregated by mass ratio rather than by contact depth: Their mass-ratio distributions differ strongly, with medians of 0.40 and 0.25, whereas their fill-out distributions are nearly coincident, and the A-type fraction rises from 13.5% to 47.9% with mass ratio but shows no comparable trend with fill-out factor. At fixed mass ratio, A-type systems nonetheless sit deeper in contact. Inverting the Roche contact condition then converts these distributions into a measurement of the secondary's radius inflation: a median value of 1.59, rising steeply toward low mass ratio. We validate this law against 166 contact binaries with published absolute parameters, wholly independent of our sample; it reproduces their measured radius ratios to within a few percent at every mass ratio, though the primaries sit above the zero-age main sequence, so the inflations we quote are lower limits. The evolution is driven by magnetic braking, which exceeds gravitational radiation by 1–2 orders of magnitude and terminates at the Darwin instability near $q = 0.09$—close to the observed turnover of the mass-ratio distribution—though the origin of the inflation remains unexplained.

## 1. Introduction

Contact binaries are close binary systems in which both components overfill their inner Roche lobes and share a common envelope. Among them the W Ursae Majoris (W UMa) systems, with orbital periods typically between 0.2 and 0.8 day, dominate the short-period end of the binary population and constitute a substantial fraction of all eclipsing variables detected in modern time-domain surveys (S. M. Rucinski 2004; B. Paczyński et al. 2006; T. Jayasinghe et al. 2020). Their astrophysical importance is threefold. They are luminous and abundant, and have been proposed as distance indicators (S. M. Rucinski 2004); they are the immediate progenitors of the rapidly rotating single stars known as FK Comae–type objects and of the blue straggler population in old clusters, since continued angular momentum loss drives them to coalescence (R. F. Webbink 1976; P. P. Eggleton & L. Kiseleva-Eggleton 2001; K. Stȩpień 2006, 2009; R. Tylenda et al. 2011; L.-Y. Zhu et al. 2016; T. Ferreira et al. 2019); and they provide the clearest observational laboratory for the physics of common-envelope energy transfer between stars (L. B. Lucy 1968; S. W. Mochnacki 1981).

Observationally, a contact binary is characterized by two quantities. The mass ratio $q = M_2/M_1 \leqslant 1$ fixes the geometry of the Roche surface. The fill-out factor $f$ measures how far the common envelope extends beyond the inner critical surface, $f = (\Omega_{\rm in} - \Omega)/(\Omega_{\rm in} - \Omega_{\rm out})$, where $\Omega_{\rm in}$ and $\Omega_{\rm out}$ are the potentials of the inner and outer critical surfaces; $f = 0$ corresponds to marginal contact and $f = 1$ to the outer Lagrangian surface (S. W. Mochnacki 1981; S. M. Rucinski 2001; X.-Z. Li et al. 2020). Together, $(q, f)$ determine the structure of the system and hence its light curve, and they are the two parameters that light-curve synthesis codes solve for.

A long-standing puzzle is the existence of two photometric subtypes. A-type systems are those in which the more massive component is the hotter of the two, W-type systems those in which it is instead the less massive component that is hotter; the subtype is therefore fixed by the mass ratio and the temperature ratio. The physical origin of this dichotomy is still debated. The classical explanation invokes the geometry of the contact surface combined with energy transfer from the primary to the secondary: At small $q$, the secondary is sufficiently underluminous relative to its surface area that the transferred energy raises its surface temperature above that of the primary, producing a W-type light curve, whereas at $q$ approaching unity the two stars are nearly identical and the primary remains hotter (L. B. Lucy 1968; L. B. Lucy & R. E. Wilson 1979). An alternative class of explanations holds that the subtypes correspond to different evolutionary states, with A-type systems being older or more evolved—a view supported by the tendency of A-type systems to have longer periods and by evidence that some A-type primaries have left the main sequence (R. F. Webbink 1976; L. Li et al. 2007; D. Jiang et al. 2014). Distinguishing between these possibilities requires knowing how the subtypes are distributed in the $(q, f)$ plane, which is precisely the plane in which both hypotheses make predictions.

The distributions of $q$ and $f$ separately have been studied extensively. S. M. Rucinski (2001) derived the mass-ratio distribution of contact binaries from the photometric amplitude distribution and found it to be strongly peaked toward small $q$, with a steep decline below $q \approx 0.2$. M. Pešta & O. Pejcha (2023) revisited the problem using a large sample and careful treatment of selection effects, and confirmed a broad, asymmetric distribution with a peak around $q \approx 0.2$–$0.3$. The fill-out factor distribution has been characterized for smaller samples, generally showing that most systems are in shallow contact, with median $f$ of order 0.1–0.3 (S. M. Rucinski 1998; S. Csizmadia et al. 2007; X.-Z. Li et al. 2024; S. Kouzuma 2025; K. Li & L.-H. Wang 2025), and individual systems and small groups continue to be added (H. Kim et al. 2016; C. Barani et al. 2022; E. Paki et al. 2025). The samples themselves have also grown rapidly: Neural-network solutions of multiband light curves now allow contact systems to be fitted in bulk (K. Li et al. 2025), and dedicated radial-velocity programmes have measured absolute parameters for well over a hundred systems (K. Li et al. 2026). Most recently, A. Poro et al. (2026) applied unsupervised clustering to the $f$ distribution of 796 systems and identified three contact classes with boundaries near $f = 0.26$ and 0.56, finding the mass ratio to be the strongest predictor of $f$ among the parameters they considered. What has received less attention is the *joint* distribution: Whether the A and W subtypes occupy different regions of the $(q, f)$ plane and, if so, which of the two variables drives the segregation. That gap matters, because the marginal distributions constrain the problem only partly. A mass-ratio distribution measured without regard to contact depth averages over systems at very different stages of contact, and a fill-out distribution measured without regard to mass ratio does the reverse; each is a projection of the plane in which the two candidate explanations of the dichotomy actually make their predictions. A joint treatment also permits a test the marginal ones cannot perform—whether a fill-out difference between the subtypes survives at fixed mass ratio, which is the question of whether the deeper contact of A-type systems is a property of the subtypes or only a consequence of their different mass-ratio compositions.

The comparison with those studies can be made explicit. M. Pešta & O. Pejcha (2023) measured the shape of the mass-ratio distribution with a careful treatment of selection effects, and the fill-out statistics describe how deeply contact systems are immersed; both are distributions of the population as a whole, each obtained by summing over the other variable. Neither can therefore say whether the two subtypes occupy different parts of the plane—either would be unchanged if the subtypes were interchanged. A. Poro et al. (2026) came closest to the question we ask: Their random-forest analysis finds the mass ratio to be the strongest single predictor of the fill-out factor, a result we confirm with a much larger sample size in Section 3.5. But a predictor of $f$ is not the same as the variable that segregates the subtypes, and with 796 systems, the comparison cannot be pushed to a fixed mass ratio. That is what the joint distribution and the present sample size allow. The incremental insight we report is that it is the mass ratio, not the contact depth, that separates the subtypes, and that the subtypes differ in $f$ only once $q$ is held fixed.

In this paper—a companion to our earlier study of the same systems (X.-Z. Li et al. 2024, hereafter Paper I)—we address that question using the 11,110 contact-binary light-curve solutions of Paper I, all with $P < 0.5$ day, and we interpret the results within the standard angular-momentum-loss framework using exact Roche geometry. The division of labor between the two papers is deliberate. Paper I is a survey: It assembles the sample, solves the light curves, and reports the physical parameters of individual systems, with no statistical treatment of the ensemble and no attempt to relate the parameters to one another. Here we add nothing to the solutions themselves—we take them as given and ask what the structure of the resulting $(q, f)$ plane implies. The two questions we put to it are new: Whether the subtypes are segregated by $q$ or by $f$, and what the contact condition, inverted, says about the structure of the secondary. The second in particular puts the catalog to a use its own paper did not, since it is the geometry rather than the parameters that is being interrogated. Section 2 describes the sample. Section 3 presents the nonparametric statistical results. Section 4 develops the Roche-geometry inversion that converts the observed $(q, f)$ pairs into a measurement of the secondary's radius inflation, and tests the resulting law against independent systems. Section 5 compares the two angular-momentum-loss mechanisms and locates the Darwin limit. Section 6 discusses the implications, the consistency checks the picture passes, and the discrepancies that remain. Finally, Section 7 summarizes.

## 2. Data

### 2.1. Sample

We analyze the 11,110 short-period contact-binary light-curve solutions of X.-Z. Li et al. (2024). The sample was assembled and solved in that work, and we adopt it here without modification; we summarize only the properties relevant to the present analysis and refer the reader to X.-Z. Li et al. (2024) for the target selection, the photometric data, and the light-curve synthesis procedure. Every symbol we use is defined where it first appears; for reference, the full notation is collected in Table A1.

Each entry contains the orbital period $P$ (in days), the mass ratio $q$, the fill-out factor $f$, the ratio of secondary to primary surface temperature $T_s/T_p$, and a photometric subtype classification (A or W). The sample is restricted to short periods, $0.2057 \leqslant P \leqslant 0.4999$ day. It contains no missing values and no duplicate entries. The mass ratio lies in $0.04 \leqslant q \leqslant 1.00$ and the fill-out factor in $0.013 \leqslant f \leqslant 0.988$; no values fall outside their physically permitted ranges.

Because the sample was defined in Paper I rather than drawn afresh here, its selection function—in particular the completeness as a function of $q$, $f$, and $P$—enters the interpretation of the mass-ratio distribution and is revisited in Section 6.4. The statistical results of Section 3 and the geometric inversion of Section 4, by contrast, depend only on the internal consistency of the solutions and not on how the sample was selected.

### 2.2. A Note on the Classification Variable

The sample comprises 8711 W-type systems (78.4%) and 2399 A-type systems (21.6%), a ratio of A:W = 1:3.63. That is lower than the 35.5% (A:W = 1:1.82) reported by K. Li & L.-H. Wang (2025) for 12,201 ASAS-SN contact binaries, of which 4332 are A type and 7869 W type, and the direction of the difference is what the period range of our sample would produce. A-type systems are systematically the longer-period ones at a given mass ratio (Section 6.2), and the A-type fraction here rises from 17.2% for $P < 0.30$ day to 40.6% in the highest-period bin, $0.45 \leqslant P < 0.50$ day, nearly twice the sample-wide value. The restriction to $P < 0.5$ day truncates the distribution precisely where A-type systems become common, so a sample extending to longer periods should show a larger A-type fraction than ours, as Li & Wang's does. The 21.6% measured here is therefore a lower limit on the A-type fraction of the contact-binary population, and A/W ratios can only be compared between samples whose period and mass-ratio ranges match.

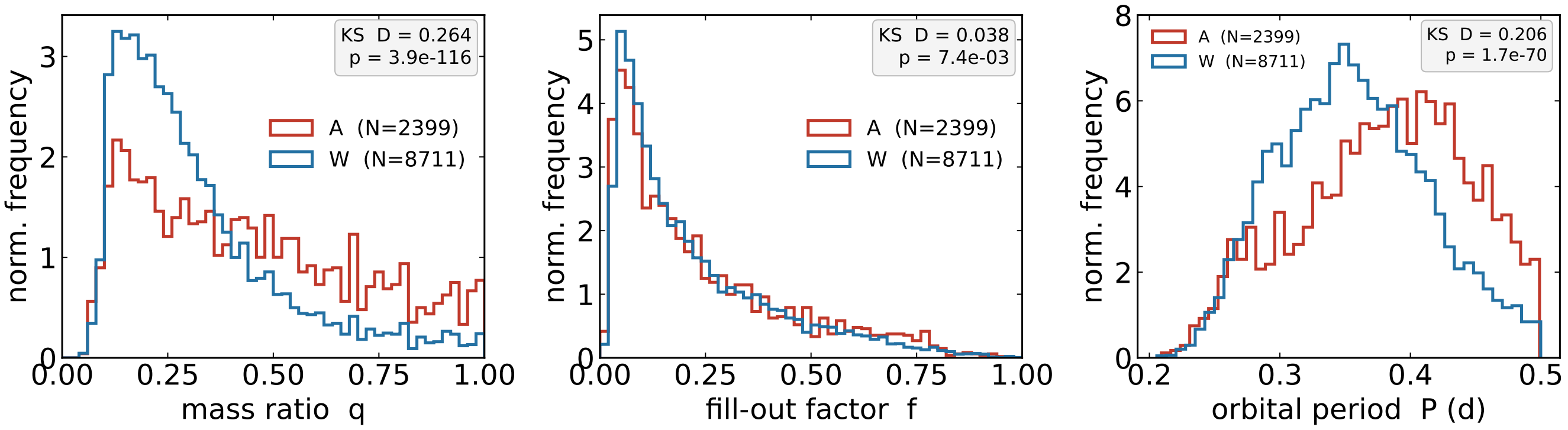

**Figure 1.** Marginal distributions of mass ratio $q$ (left), fill-out factor $f$ (center), and orbital period $P$ (right) for A-type (red) and W-type (blue) systems, normalized to unit area. The two-sample Kolmogorov–Smirnov statistic and $p$-value are given in each panel. The mass-ratio distributions are clearly distinct; the fill-out distributions are nearly coincident.

**Table 1**
Sample Statistics by Subtype

| Subtype | N | $q$ Median | $f$ Median | $P$ Median (days) | $q$ (**25%–75%**) | $f$ (**25%–75%**) |
| --- | --- | --- | --- | --- | --- | --- |
| A | 2,399 | 0.400 | 0.170 | 0.3856 | 0.210–0.630 | 0.076–0.343 |
| W | 8,711 | 0.250 | 0.156 | 0.3532 | 0.170–0.390 | 0.078–0.312 |
| All | 11,110 | 0.270 | 0.160 | 0.3589 | 0.170–0.440 | 0.078–0.320 |

It is essential for what follows to note that the classification rests on the mass ordering of the two components compared with their temperature ordering, so that $T_s/T_p$ is not an independent measurement: Once the components are ordered by mass, A-type systems satisfy $T_s/T_p \leqslant 1$ and W-type systems $T_s/T_p \geqslant 1$ by construction. In our sample, the two groups are indeed cleanly separated, with $0.73 \leqslant T_s/T_p \leqslant 1.00$ (median 0.98) for A type and $1.00 \leqslant T_s/T_p \leqslant 1.43$ (median 1.05) for W type, and the two-sample Kolmogorov–Smirnov (KS) statistic on this variable is $D = 0.957$—a difference that is definitional rather than physical. We therefore exclude $T_s/T_p$ from all tests of physical difference between the subtypes; the informative variables are $q$ and $f$.

## 3. Observational Results

### *3.1. Marginal Distributions*

Table 1 lists the sample statistics. The median mass ratio is 0.40 for A-type and 0.25 for W-type systems, and the median fill-out factor is 0.170 and 0.156, respectively. Median periods are 0.386 day (A) and 0.353 day (W).

Two-sample tests show that the $q$ distributions differ at very high significance ($D = 0.264$, $p = 3.9 \times 10^{-116}$), as do the period distributions ($D = 0.206$, $p = 1.7 \times 10^{-70}$). The marginal $f$ distributions, by contrast, differ only weakly ($D = 0.038$, $p = 7.4 \times 10^{-3}$). The common-language effect size, $P(X_A > X_W)$, is 0.645 for $q$ and 0.619 for $P$, but only 0.515 for $f$—that is, a randomly chosen A-type system exceeds a randomly chosen W-type system in mass ratio about 65% of the time, but in fill-out factor only 52% of the time.

**Table 2**
A-type Fraction as a Function of Mass Ratio

| $q$ Bin | $N$ | $A$ | $W$ | A Fraction |
| --- | --- | --- | --- | --- |
| 0.0–0.1 | 548 | 107 | 441 | 19.5% |
| 0.1–0.2 | 3204 | 462 | 2742 | 14.4% |
| 0.2–0.3 | 2519 | 341 | 2178 | 13.5% |
| 0.3–0.4 | 1643 | 307 | 1336 | 18.7% |
| 0.4–0.5 | 1063 | 305 | 758 | 28.7% |
| 0.5–0.6 | 688 | 243 | 445 | 35.3% |
| 0.6–0.7 | 451 | 184 | 267 | 40.8% |
| 0.7–0.8 | 410 | 185 | 225 | 45.1% |
| 0.8–0.9 | 298 | 128 | 170 | 43.0% |
| 0.9–1.0 | 286 | 137 | 149 | 47.9% |

**Note.** The $q$ bins are half-open intervals (*lo*, *hi*], so a system whose $q$ falls exactly on an edge belongs to the lower row; the first row is closed at both ends.

Figure 1 shows the marginal distributions. The mass-ratio histogram is strikingly bimodal in appearance: W-type systems peak sharply near $q \approx 0.15$–$0.20$, while A-type systems show a much broader distribution extending to $q \approx 1$. The fill-out distributions of the two subtypes, in contrast, are nearly indistinguishable in their bulk.

### *3.2. The Subtype Mixture in the* q–f *Plane*

The weak marginal difference in $f$ conceals a strong conditional difference. Table 2 tabulates the A-type fraction as a function of mass ratio. The fraction rises from 13.5% in the $0.2 < q \leqslant 0.3$ bin to 47.9% in $0.9 < q \leqslant 1.0$, against a sample-wide value of 21.6%, and it does so generally rather than strictly; the single step

**Table 3**
Fill-out Factor Comparison within Fixed Mass-ratio Bins

| $q$ Range | $N_A$ | $N_W$ | Median $f$ (A) | Median $f$ (W) | KS $D$ | KS $p$ |
|---|---|---|---|---|---|---|
| 0.1–0.2 | 462 | 2742 | 0.334 | 0.263 | 0.134 | $1.2 \times 10^{-6}$ |
| 0.2–0.3 | 341 | 2178 | 0.181 | 0.153 | 0.113 | $9.3 \times 10^{-4}$ |
| 0.3–0.4 | 307 | 1336 | 0.143 | 0.114 | 0.147 | $3.5 \times 10^{-5}$ |
| 0.4–0.5 | 305 | 758 | 0.130 | 0.096 | 0.160 | $2.4 \times 10^{-5}$ |
| 0.5–0.6 | 243 | 445 | 0.121 | 0.105 | 0.122 | $1.7 \times 10^{-2}$ |
| 0.6–0.7 | 184 | 267 | 0.124 | 0.094 | 0.157 | $8.0 \times 10^{-3}$ |
| 0.7–0.8 | 185 | 225 | 0.109 | 0.093 | 0.120 | 0.099 |

**Note.** The $q$ bins are the same as those of Table 2 and use the same convention: They are half-open intervals (*lo*, *hi*], so that a system with $q$ exactly equal to a bin edge belongs to the lower row. The seven bins therefore partition the same systems as the corresponding rows of Table 2, and the counts can be read against each other directly.

that reverses is the drop from 45.1% in $0.7 < q \leqslant 0.8$ to 43.0% in $0.8 < q \leqslant 0.9$, which is $2.2 \pm 3.8$ percentage points, or $0.6\sigma$, and carries no weight.

The low-$q$ end is more interesting than a monotonic rise would suggest. The fraction reaches a minimum of 13.5%–14.4% at $q = 0.1$–$0.3$, and rises again to 19.5% when $q < 0.1$. That upturn is not a small-number artifact: With 548 systems, the binomial uncertainty on 19.5% is 1.7%, so the excess over the adjacent bin is $5.1\% \pm 1.8\%$ percentage points, significant at $2.8\sigma$. It is not, however, an excess over the sample as a whole—against the 7,358 systems with $q > 0.2$, whose A-type fraction is 24.9%, the $q < 0.1$ (19.5%) is $3.0\sigma$ *low*. The mass-ratio dependence of the A-type fraction is therefore not monotonic at all: It has a minimum near $q \approx 0.2$ and turns up on both sides of it. We return to the implications in Sections 6.1 and 6.4.

The same exercise as a function of $f$ yields no comparable trend: The A-type fraction varies between 19.7% and 34.4% across the range $0 < f < 0.8$, with no monotonic behavior. The 95% confidence intervals on these fractions span $\pm 1\%$–$6\%$ percentage points at the sample size of the individual bins, small compared with the factor of 3.5 by which the A-type fraction changes across the mass-ratio range. The contrast is unambiguous: The subtype segregation is driven by the mass ratio, not by the fill-out factor.

### 3.3. *A* q-*matched Comparison of the Fill-out Factor*

Because the two subtypes have different $q$ distributions and $q$ and $f$ are correlated (Section 3.5), the weak marginal difference in $f$ could be an artifact of differing mass-ratio composition. We therefore compare $f$ distributions within narrow $q$ bins (Table 3).

In every bin the A-type median exceeds the W-type median. The difference is significant at $p < 0.02$ for $q$ between 0.1 and 0.7—at $p < 0.01$ in five of the six bins, the exception being $0.5 < q \leqslant 0.6$, where $p = 0.017$. The median difference is 0.016–0.071 in $f$, corresponding to a relative difference of 15%–36%. The fill-out difference is therefore intrinsic to the subtypes and not a consequence of their differing mass-ratio distributions, and the two median ridges are offset at every mass ratio.

### 3.4. *Density Structure*

We bin the sample in the $(q, f)$ plane on a $50 \times 50$ grid and smooth with a Gaussian kernel of 0.9 bin widths (Figure 2). The peaks of the two distributions are located at very different places:

(1) A type: peak at $(q, f) \approx (0.53, 0.05)$, peak density 7.2 counts per bin.

(2) W type: peak at $(q, f) \approx (0.19, 0.07)$, peak density 43.2 counts per bin.

(3) Combined: peak at $(q, f) \approx (0.19, 0.07)$.

The W-type distribution is thus roughly 6 times more concentrated in the corner of the plane defined by low $q$ and shallow contact, whereas the A-type distribution is broad and extends across the full range of $q$. The boundary between the two normalized densities runs diagonally, from about $(q, f) = (0.35, 0.5)$ to $(0.45, 0.05)$: W-type systems dominate the low-$q$ region at every fill-out factor, and A-type systems the high-$q$ region.

### 3.5. *Correlations*

Both subtypes show a significant negative correlation between mass ratio and fill-out factor, with a Spearman's $\rho = -0.366$ for A type and $\rho = -0.409$ for W type (both $p \approx 0$). That the mass ratio should be the variable most tightly coupled to the contact depth is corroborated independently: A. Poro et al. (2026) find it to be the dominant predictor of $f$ in a sample of 796 systems analyzed by entirely different means. The slope is similar in the two cases, so the offset between the ridges is roughly constant in $\log f$. The period correlates positively with $f$ ($\rho = +0.276$ for A, $+0.152$ for W; both highly significant)—longer-period systems are in deeper contact—and weakly negatively with $q$ for A-type ($\rho = -0.165$) but essentially not at all for W-type ($\rho = -0.029$).

## 4. Roche Geometry and the Secondary Inflation

### 4.1. *Numerical Roche Solver*

To interpret the observed $(q, f)$ distribution, we require an accurate mapping from $(q, f)$ to the radii of the two components. We solve the Roche potential numerically:

$$\Omega(x, y, z) = \frac{1}{r_1} + \frac{q}{r_2} + \frac{1 + q}{2}(x^2 + y^2) - qx, \tag{1}$$

in units where $G = 1$, the separation is unity, and the total mass is unity, with the primary at the origin and the secondary at (1, 0, 0). The inner and outer critical potentials $\Omega_{\rm in}$ and $\Omega_{\rm out}$ are obtained by locating the Lagrange points $L_1$ and $L_2$ with a Brent root find on $\partial\Omega/\partial x = 0$ along the $x$-axis. For a given fill-out factor $f$, the contact surface is the equipotential $\Omega_c = \Omega_{\rm in} - f(\Omega_{\rm in} - \Omega_{\rm out})$. The equivalent radius of each lobe is obtained by integrating the volume of the region enclosed by that surface and bounded by the plane $x = x_{L_1}$, which is the standard convention for partitioning a contact envelope. Two features of the volume integration are easy to get wrong; both are described in Appendix A, together with the numerical implementation.

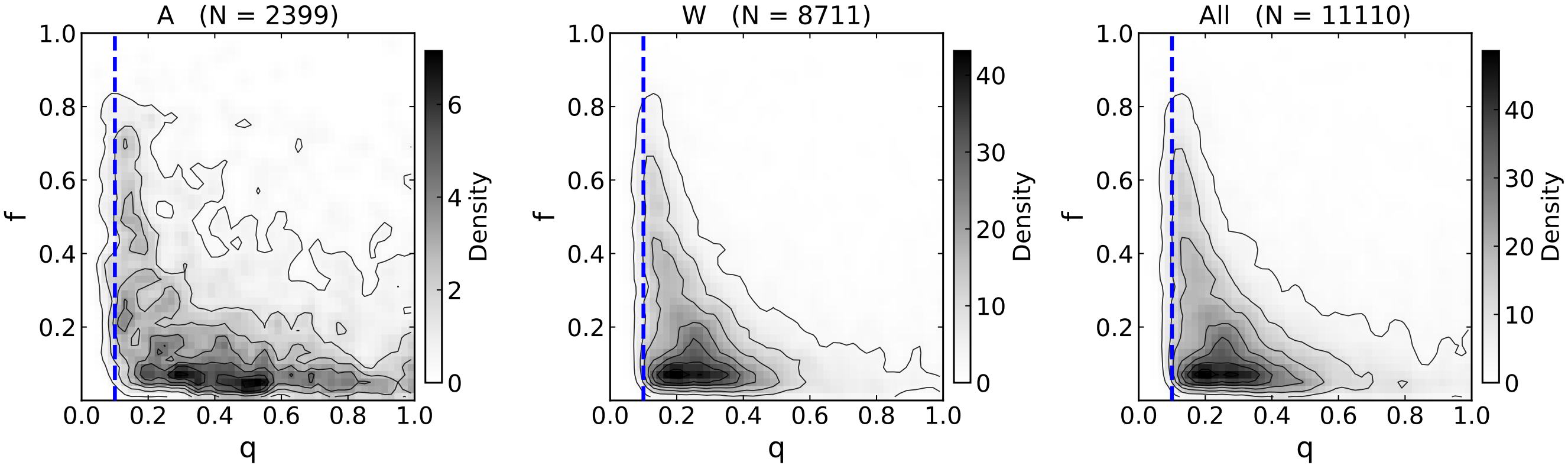

**Figure 2.** Smoothed density of systems in the $q$–$f$ plane for the A type (left), W type (center), and the full sample (right). The grayscale is linear in counts per bin. Contours are drawn at fixed fractions of the peak. The dashed blue line marks the conventional threshold $q = 0.1$, below which contact binaries are described as having an extremely low mass ratio.

We validate the solver against the analytic fitting formula of P. P. Eggleton (1983):

$$\frac{r_L}{a} = \frac{0.49\, q_r^{2/3}}{0.6\, q_r^{2/3} + \ln(1 + q_r^{1/3})}, \tag{2}$$

where $q_r$ is the ratio of the mass of the star to that of its companion. At $f \rightarrow 0$, the numerical lobe radii agree with Equation (2) to better than 0.8% over the entire range $0.05 \leqslant q \leqslant 1.0$ (Figure A1 in Appendix A). At $q = 1$ ,the two lobes are identical by symmetry with $r_L/a = 0.3799$ against the analytic value of 0.3789, a difference of 0.26%.

### 4.2. Inversion: Measuring the Secondary's Radius Inflation

With the geometry in hand, the contact condition for a system in which both stars fill the common surface can be written as

$$\begin{aligned} r_1(q, f)\, a &= R_\odot M_1^{\xi}, \\ r_2(q, f)\, a &= R_\odot M_2^{\xi}(1 + \delta_2), \end{aligned} \tag{3}$$

where $\xi$ is the exponent of the mass–radius relation, assumed here to be $\xi = 0.8$ for the primary (i.e., the primary is taken to be on the zero-age main sequence), and $\delta_2$ is the factor by which the secondary's radius exceeds the zero-age main sequence radius for its mass. Eliminating the separation $a$ between the two equations gives a relation involving only $q, f$, and $\delta_2$:

$$\frac{r_1(q, f)}{r_2(q, f)} = \frac{q^{-\xi}}{1 + \delta_2}. \tag{4}$$

Equation (4) can be inverted: For every observed $(q, f)$ pair, it yields a direct measurement of $\delta_2$. This is the principal advantage of working in the $(q, f)$ plane—the observable quantities determine the structural quantity without requiring radial velocities, photometric masses, or distances.

The measured inflation is shown in Figure 3. The inferred inflation falls smoothly and monotonically with increasing mass ratio, from $\delta_2 = 1.535$ at $q \approx 0.08$ to $\delta_2 = 0.008$ at $q \approx 0.98$. Equivalently, the secondary's radius is a factor $R_2/R_{\rm ZAMS}(M_2)$ of 2.53 at the lowest mass ratios and 1.01 at $q \rightarrow 1$, with a sample median of 1.59 (16%–84% range 1.23–2.05). At $q \rightarrow 1$, where the two stars are nearly identical, Equation (4) requires $\delta_2 \rightarrow 0$, and the data indeed return a value consistent with zero—a useful internal consistency check.

Equation (4) is a deterministic transformation of the observed $(q, f)$ pair, so by itself it does not establish that the inferred inflation is real: It establishes what the *shape* of the $f(q)$ relation requires of the secondary under the stated assumptions. Its value is that it converts $f$, a light-curve fitting parameter of obscure physical meaning, into a physical quantity, and that it does so across a sample 2 orders of magnitude larger than any existing radial-velocity sample. Whether the result is correct is a separate question, which we address by external test in Section 4.4.

### 4.3. Comparison with Energy-transfer Models

The standard interpretation of the secondary's inflation is that energy transferred from the primary through the common envelope raises the secondary's luminosity, and hence its radius. Parameterizing the transferred luminosity as a fraction $\eta$ of the primary's luminosity, and adopting a Hayashi-like response $R \propto L^{1/2}$ appropriate for a fully convective star of nearly constant effective temperature, gives

$$\delta_2 = (1 + \eta\, q^{-\alpha})^{1/2} - 1, \tag{5}$$

where $\alpha = 4$ if the primary's luminosity scales as $L \propto M^4$. Fitting Equation (5) to the measured $\delta_2(q)$, with uncertainties from the 16%–84% ranges, gives $\eta = 0.124 \pm 0.02$ and $\alpha = 1.83 \pm 0.15$, but with a reduced coefficient of determination of only $R^2 = 0.32$.

The failure is not marginal. The measured inflation is much flatter than the $q^{-4}$ dependence that a luminosity ratio with a Hayashi-like radius response implies: Its logarithmic slope steepens from about $-0.7$ below $q = 0.2$ to about $-4$ near $q = 0.8$, so no single power law describes it, and fixing $\alpha = 4$ gives a fit worse than a horizontal line ($R^2 = -1.3$; Figure 3, left panel). We conclude that the simple energy-transfer picture, with a Hayashi-like radius response, does not account for the measured inflation law. Possible resolutions include a radius response shallower than $L^{1/2}$, a transfer efficiency that itself depends on $q$ and on the contact depth, or an additional source of inflation such as the non-thermal-equilibrium state induced by rapid mass transfer. We return to this in Section 6.3, but we emphasize that this measurement stands independently of any of these interpretations: It follows from the contact condition alone.

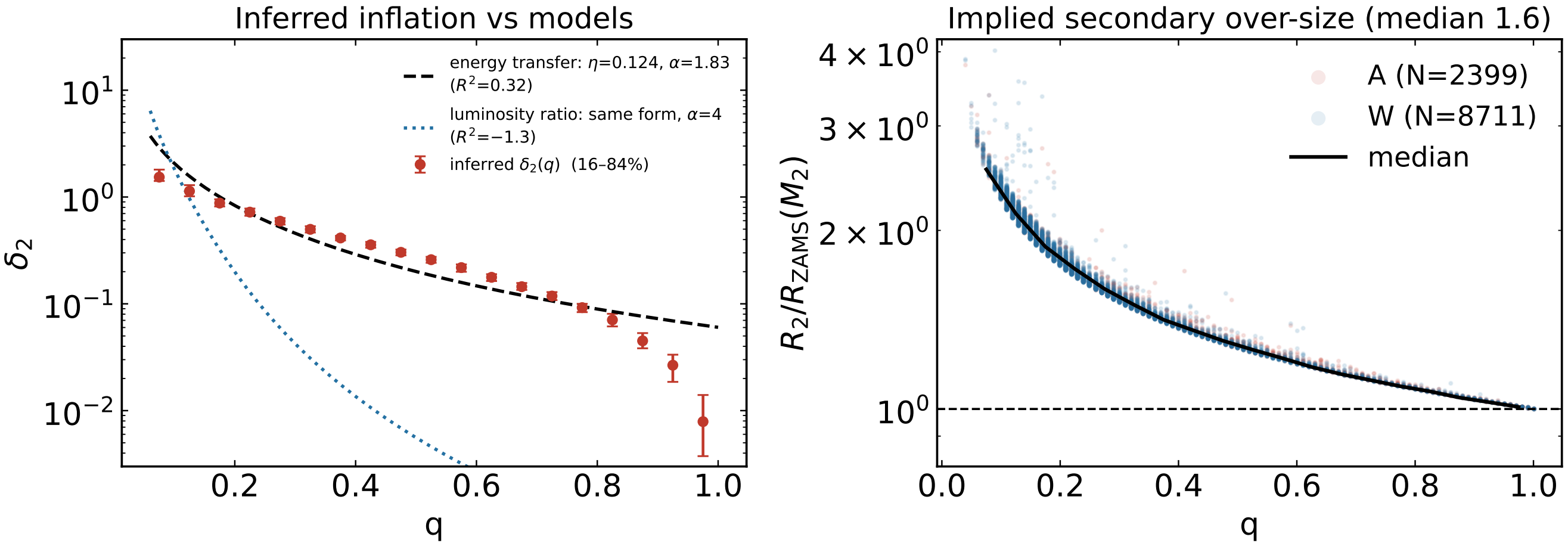

**Figure 3.** Left: secondary radius inflation $\delta_2$ inferred from the contact condition (Equation (4)), with 16%–84% ranges, compared with the energy-transfer form of Equation (5) fitted to the data ($\eta = 0.124$, $\alpha = 1.83$, $R^2 = 0.32$) and with the same form at $\alpha = 4$ ($R^2 = -1.3$), the exponent implied by a luminosity ratio with a Hayashi-like radius response. Right: the implied ratio of the secondary radius to the zero-age main sequence radius for its mass, for individual systems (points) and binned medians (line). The cross-validation of this law against independent absolute parameters is shown in Figure 4. The per-system values and the binned medians shown in this figure are available as Data behind the Figure.

(The data used to create this figure are available in the online article.)

We note explicitly that $\delta_2$ is degenerate with the assumed value of $\xi$ and with the assumption that the primary is on the zero-age main sequence. As the identity of Equation (6) below shows, an evolved primary makes the true inflation *larger* than the value we infer, so the numbers reported here are lower limits; Section 4.4 measures the size of that effect with real data.

### 4.4. Cross-validation against Published Absolute Parameters

An external check is essential, and the published absolute parameters of contact binaries supply one. We use two samples that are wholly independent of ours: the 54 contact systems of S. Deb & H. P. Singh (2011), whose combined photometric and radial-velocity solutions give $M_1$, $M_2$, $R_1$, $R_2$, $q$ and $f$, and the compilation of 112 contact binaries by K. Gazeas & K. Stepień (2008), drawn from published light-curve and radial-velocity solutions. Together, they provide 166 systems spanning $q = 0.07–0.85$ and $P = 0.22–0.88$ day. They are not the only source of absolute parameters for close binaries (S. Zola et al. 2010; D. M. Rowan et al. 2023), and larger radial-velocity samples are now becoming available (K. Li et al. 2026); the two adopted here are those whose published tables give both the mass ratio and the fill-out factor for every system, which is what the test requires.

One subtlety had to be settled first. We order the components by mass, so that $q = M_2/M_1 \leqslant 1$ by definition, and the same convention underlies the light-curve solutions we analyze. The Deb & Singh catalog instead labels the components by eclipse, its "primary" being the star eclipsed at primary minimum, which need not be the more massive one. That is a labeling convention only, and it is not the A/W classification, which as noted in Section 2.2 follows from the mass ratio and the temperature ratio; the two need not agree, and in this catalog they do so only approximately. The catalog reveals the labeling on its own: 21 of the 54 systems have a tabulated mass ratio exceeding unity and require $M_1 \leftrightarrow M_2$ and $R_1 \leftrightarrow R_2$ before use. Twenty of those 21 are W-type systems and the twenty-first is an A-type system. The Gazeas & Stępień catalog needed no such treatment: All 112 of its systems already satisfy $M_1 > M_2$, and reproduce the tabulated mass ratios to better than 0.001. We apply the swap wherever $q > 1$ and confirm that all 166 systems then satisfy $q \leqslant 1$.

Writing the directly measured inflation as $\delta_2^{\mathrm{meas}} = R_2/R_{\mathrm{ZAMS}}(M_2) - 1$ and dividing it into the estimator of Equation (4) gives an identity,

$$\frac{1 + \delta_2^{\mathrm{law}}}{1 + \delta_2^{\mathrm{meas}}} = \frac{R_{\mathrm{ZAMS}}(M_1)}{R_1}, \tag{6}$$

which makes the comparison do double duty: It tests whether the law reproduces the observed radius ratios, and it measures the bias introduced by placing the primary on the zero-age main sequence.

The test is passed. Binning the combined sample in mass ratio, the left-hand side matches $R_{\mathrm{ZAMS}}(M_1)/R_1$ over $q = 0.05–0.85$ with a mean absolute difference of 0.015 and a maximum of 0.032, and each sample passes on its own (Figure 4). The law therefore reproduces the radius ratios of independent samples to within a few percent at every mass ratio, down to $q = 0.07$.

The second half of the test returns a quantitative systematic rather than a null result. The primaries of the cross-validation systems are not on the zero-age main sequence: Their median $R_1/R_{\mathrm{ZAMS}}(M_1)$ is 1.109 for the Deb & Singh systems and 1.055 for the Gazeas & Stępień systems, or 1.075 for the two combined (Figure 4, right). Equation (6) propagates this into the inferred inflation, so the true secondary inflation exceeds the values we report by that factor. We therefore regard the inflations in Figure 3 as lower limits—correct in shape, low in normalization by roughly 7.5%. This is consistent with the expectation, developed in Section 6.1, that at least some contact-binary primaries are mildly evolved.

### 4.5. A Zero-parameter Prediction of the Fill-out Factor

The measured inflation supplies a further test that requires no model of the mass-transfer rate. Once $\delta_2(q)$ is fixed by the inversion of Section 4.2, the contact condition fixes $f$ as a function of $q$ with no remaining freedom. The resulting curve, compared with all 11,110 systems in Figure 5, follows the observed decline of the median fill-out factor with increasing

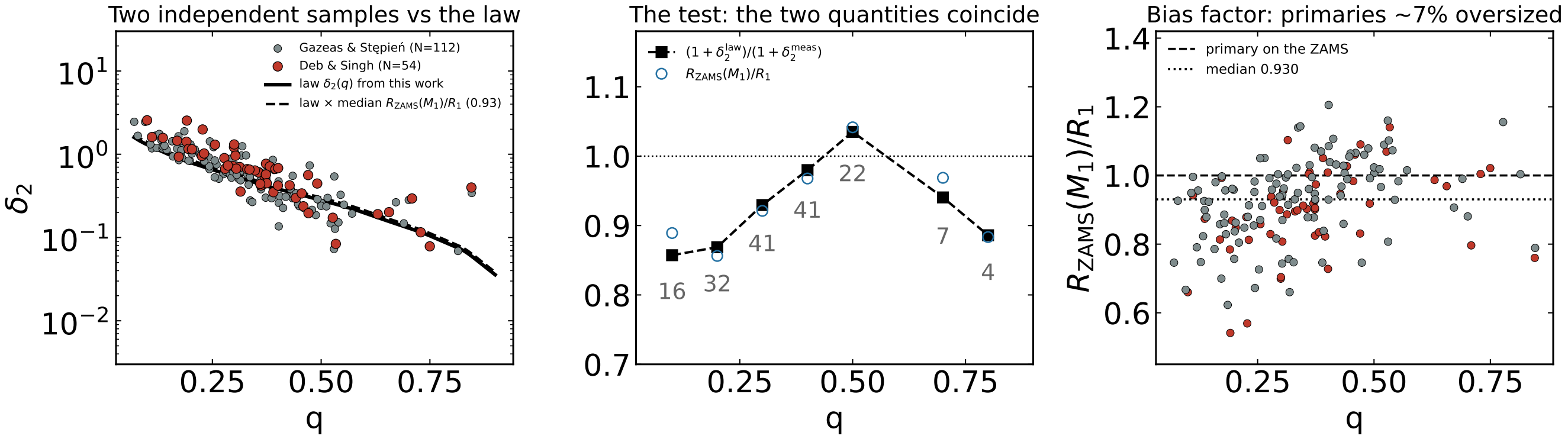

**Figure 4.** Cross-validation of the inferred inflation against two independent samples of contact binaries with published absolute parameters, 166 systems in total. Left: the directly measured inflation $\delta_2 = R_2/R_{\rm ZAMS}(M_2) - 1$ for the 112 systems of K. Gazeas & K. Stepień (2008) and the 54 systems of S. Deb & H. P. Singh (2011), compared with the law of this work and with the same law scaled by the median $R_{\rm ZAMS}(M_1)/R_1 = 0.93$ measured from those systems. Center: the identity of Equation (6). The filled squares are its left-hand side evaluated in mass-ratio bins; the open circles are $R_{\rm ZAMS}(M_1)/R_1$ measured in the same bins. The two coincide to within 0.032 everywhere, which is the test. Right: the bias factor $R_{\rm ZAMS}(M_1)/R_1$ for individual systems; its median of 0.930 shows that the primaries are about 7.5% larger than zero-age main sequence stars of the same mass. The per-system values and the binned comparison shown in this figure are available as Data behind the Figure.

(The data used to create this figure are available in the online article.)

mass ratio and runs through the ridge of the observed cloud over the range where the inversion is well conditioned ($0.1 \lesssim q \lesssim 0.9$). It should be read as a median relation rather than as a fit to individual systems: Because it is obtained from the median inflation while the data are summarized by the median fill-out factor, and the two need not belong to the same systems, an offset between them is not unexpected at low mass ratio, where the inversion is most sensitive; the residual waviness of the curve reflects that same sensitivity. The vertical scatter about it is the thermal relaxation cycle, whose amplitude the model does not predict.

## 5. Angular Momentum Loss and the Darwin Limit

Contact binaries evolve under the loss of orbital angular momentum. In this section, we compare the two standard loss mechanisms for the period range of the sample and compute the mass ratio at which the Darwin instability terminates the evolution. Both are properties of the contact configuration itself and do not require a model of the mass-transfer rate.

Contact binaries are driven by the loss of orbital angular momentum, and the present-day angular momenta of contact systems are well documented (K. Gazeas & P. Niarchos 2006). We include the two standard contributions. Gravitational-wave radiation gives, for a circular orbit (P. C. Peters 1964),

$$\dot{J}_{\rm GR} = -\frac{32}{5}\frac{G^4}{c^5}\frac{M_1^2 M_2^2 (M_1 + M_2)}{a^5}\frac{P}{2\pi}. \tag{7}$$

These components are magnetically active—flares from the primary component of a contact binary have now been confirmed directly (L.-Z. Li et al. 2024)—and magnetic braking, which dominates for the low-mass, fully convective components considered here, is taken in the saturated form:

$$\dot{J}_{\rm MB} = -3.8 \times 10^{-30}\, M_2 R_2^4\, \omega_{\rm eff}^2\, \omega \quad ({\rm cgs}), \tag{8}$$

with $\omega_{\rm eff} = \min(\omega, \omega_{\rm sat})$, following the F. Verbunt & C. Zwaan (1981) prescription as generalized by S. Rappaport et al. (1983). We adopt $P_{\rm sat} = 0.5$ day; because the entire sample has $P < 0.5$ day, all systems are in the saturated regime and the results are insensitive to the exact saturation threshold, though they do depend on the adopted functional form.

For a representative primary mass $M_1 = 1.4\,M_\odot$, gravitational-wave radiation is entirely negligible: $\tau_{\rm GR}$ lies between 3 and $8 \times 10^{10}$ yr across $q = 0.15$–$0.85$, 1–2 orders of magnitude longer than the magnetic braking timescale. Magnetic braking itself falls from $3.7 \times 10^9$ yr at $q = 0.15$–$2.2 \times 10^8$ yr at $q = 0.85$, and the total angular-momentum-loss timescale is set by it over the same range, falling from $3.5 \times 10^9$ to $2.1 \times 10^8$ yr. Magnetic braking therefore sets the pace of contact-binary evolution in this period range.

These timescales each refer to an independent configuration at the stated mass ratio, not to a stage along an evolutionary track; they should be used to compare the relative importance of the two loss mechanisms, and not as a measure of evolutionary duration.

### *5.1. The Darwin Limit*

A synchronized binary becomes dynamically unstable when the spin angular momentum exceeds one-third of the orbital angular momentum (P. P. Eggleton et al. 1998). We evaluate the ratio for the contact configuration itself, using the same geometry as the inversion of Section 4.2: The primary is placed on the zero-age main sequence, $R_1 = R_\odot M_1^\xi$, and the secondary takes the inflated radius $R_2 = r_2(q, f)\,a$ implied by the same contact solution, so that

$$\frac{J_{\rm spin}}{J_{\rm orb}} = k^2\, \frac{M_1 R_1^2 + M_2 R_2^2}{[M_1 M_2/(M_1 + M_2)]\, a^2}, \tag{9}$$

with $k^2$ the dimensionless gyration constant, $I = k^2 M R^2$. The instability is reached at

$$q_{\rm Darwin} \approx 0.094, \tag{10}$$

essentially independent of primary mass over $0.8 \leqslant M_1/M_\odot \leqslant 2.2$.

The gyration constant is the one free quantity here, and $q_{\rm Darwin}$ is nearly proportional to it: Because $J_{\rm spin} \propto k^2$, doubling $k^2$ from 0.08 to 0.16 raises the threshold mass ratio from 0.094 to 0.174. The value is not well determined, and the literature reflects that: F. A. Rasio (1995) neglected the spin of

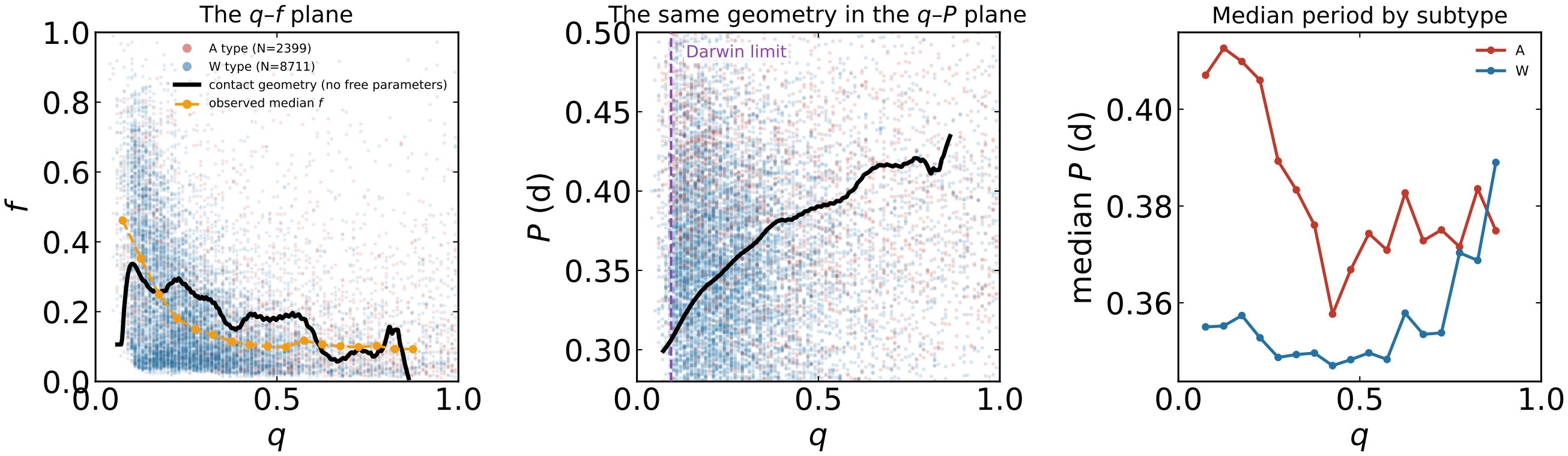

**Figure 5.** Zero-parameter predictions of the contact geometry, compared with the data. Left: the fill-out factor obtained by inverting the contact condition with the measured $\delta_2(q)$ (solid curve), over the observed $q$–$f$ cloud (11,110 systems); the dashed curve is the median of the observed fill-out factor in mass-ratio bins. Center: the same geometry in the period–mass-ratio plane, with the Darwin limit marked; the curve follows from the contact condition with $M_1 = 1.4\,M_\odot$ and is not adjusted to the data. Right: median period in mass-ratio bins for the two subtypes; the offset at fixed $q$ is not reproduced by a picture in which $P$ depends only on $(q, M_1)$. The contact path and the binned medians shown in this figure are available as Data behind the Figure.

(The data used to create this figure are available in the online article.)

the secondary altogether and obtained a minimum mass ratio near 0.09; L. Li & F. Zhang (2006) solved the same stability problem with $k_1^2 = k_2^2 = 0.06$ and found 0.071 and 0.078 for marginal and outer-lobe contact, respectively; and N. R. Landin et al. (2009) computed gyration radii for low-mass stars directly rather than adopting a single value. We adopt $k^2 = 0.08$, close to the value for an $n = 3$ polytrope, $k^2 = 0.075$ (B. Arbutina & S. Wadhwa 2024), appropriate to the largely radiative interior of a $1.4\,M_\odot$ component, and we apply the same value to both stars because they have comparable masses and, in a contact configuration, comparable surface gravities; the fully convective limit, $n = 1.5$, would instead give $k^2 = 0.205$ (B. Arbutina & S. Wadhwa 2024). Neither component is a zero-age main-sequence star—the secondaries are inflated by a median factor near 1.6 and the primaries by about 7.5% (Section 4.4)—and inflation lowers the central condensation, pushing $k^2$ upward from the polytropic value. The calculation is therefore best read as a family: Over $k^2 = 0.075$–$0.12$, $q_{\rm Darwin}$ runs from 0.089 to 0.134.

The data restrict that family. If the Darwin instability terminates the evolution, systems below $q_{\rm Darwin}$ should be rare, since they are in the brief phase that precedes coalescence; more of them would be seen the larger $k^2$ is taken to be. At the adopted $k^2 = 0.08$, 310 systems—2.8% of the sample—lie below 0.094, a small tail of the kind the picture predicts. At $k^2 = 0.12$, the threshold moves to 0.134 and 14% of the sample would have to be caught in that phase; at the fully convective $k^2 = 0.205$, it would be 39%. Values of $k^2$ much above about 0.1 are therefore difficult to reconcile with the observed low-$q$ tail. The constraint has a weaker counterpart on the other side: The lower value $k^2 = 0.06$ used by L. Li & F. Zhang (2006) would place $q_{\rm Darwin}$ at about 0.07 in our geometry, below the $q \approx 0.1$ at which the observed distribution turns over. The coincidence between $q_{\rm Darwin}$ and the turnover is therefore not free of the choice of $k^2$—it prefers a value near 0.08—and we do not claim it as an independent determination.

The tail below the threshold is not an artifact of the sample. Individual systems well below $q \approx 0.1$ have been found and analyzed spectroscopically (S.-Y. Zheng et al. 2021), including one identified as the lowest mass ratio known (K. Li et al. 2024), so the absence of a hard cutoff at $q_{\rm Darwin}$ is real and is what the precoalescence reading above requires.

A minimum mass ratio for W UMa systems follows from this same instability and has been recalculated recently (X. Zhang 2024). The value we obtain coincides with the observed turnover of the mass-ratio distribution: Below $q \approx 0.1$, the sample contains only 548 systems, and the distribution peaks in the bin $0.1 < q < 0.2$ rather than continuing to rise toward $q \rightarrow 0$. It also places the conventional threshold $q = 0.1$, below which contact binaries are described as having an extremely low mass ratio, on a physical footing. That boundary is defined by convention rather than derived, and the present calculation shows that it lies close to where the Darwin instability actually terminates the evolution.

## 6. Discussion

### *6.1. The Origin of the A/W Dichotomy*

The results of Section 3 constrain the origin of the dichotomy without invoking any model. The segregation between the subtypes is driven by mass ratio rather than by fill-out factor, and it survives at fixed $q$. Any viable explanation must therefore account for two facts at once: The A-type fraction climbs from about 14% to about 48% as $q$ runs from 0.25 to 0.95, and at the same mass ratio A-type systems sit systematically deeper in contact than W-type systems.

The classical geometric explanation, in which energy transferred from the primary overheats the secondary, accounts for the first of these naturally, since the secondary's luminosity deficit relative to its surface area grows rapidly as $q$ decreases. It sits less comfortably with the second. Were the effect purely geometric, the subtype at fixed $q$ ought to depend on the contact depth, because a deeper common envelope offers more opportunity for energy exchange; yet the A-type fraction is essentially flat in $f$, while A-type systems are at the same time the more deeply filling ones. A picture in which the temperature ratio is set by geometry alone must therefore explain why it is the deeper-contact systems that fail to show the W-type signature.

One feature of the mass-ratio dependence resists both readings. The A-type fraction does not fall monotonically toward low $q$: It passes through a minimum of about 14% near $q \approx 0.2$ and then rises again below $q = 0.1$, to 19.5%—a $2.8\sigma$ excess over the adjacent bin, not a small-number fluctuation (Section 3.2). Both pictures predict a decline there, the classical one because the secondary's luminosity deficit grows as $q$ falls, the evolutionary one because low $q$ is the late stage of the descent. The likeliest resolution is that the classification itself is least reliable in exactly this corner of the plane, which is why we treat the upturn as a constraint on the classifier rather than on the physics (Section 6.4).

The evolutionary alternative accommodates both facts more naturally. In the angular-momentum-loss picture, systems are expected to descend from high to low $q$, so an A-type fraction rising with $q$ is a statement that the A-type signature belongs to the earlier phase of the evolution. The systematically higher $f$ of A-type systems at fixed $q$ would then follow if the deeper contact were a consequence of the same structural difference that produces the A-type temperature ratio. We are careful to describe this as a consistency argument rather than a demonstration: It does not predict which systems are classified A and which W, because the classification turns on the temperature ratio, which we do not compute from first principles. Independent evidence nevertheless points the same way. A-type systems in our sample have longer periods than W-type systems (0.386 against 0.353 day, $p \approx 10^{-70}$), and the primaries of well-studied individual A-type systems show signs of having left the main sequence (L. Li et al. 2007; D. Jiang et al. 2014). A-type systems also show systematic monotonic orbital-period variations, which have been analyzed statistically (S. Kouzuma 2026).

### 6.2. The Period–Mass-ratio Relation

The same contact geometry makes a second prediction that can be tested against the orbital periods, which played no part in constructing it. Whereas in the mass-transfer picture the period falls as $q$ falls, the contact condition by itself fixes $P$ as a function of $q$ and $M_1$: At $q = 0.6$, it gives $P = 0.40$ day, and at the Darwin limit $q = 0.094$, it gives $P = 0.31$ day. The locus has no adjustable shape, since no angular-momentum-loss parameters enter it (Figure 5, center).

The geometry reproduces the overall period offset between the subtypes: With $M_1 = 1.39\,M_\odot$, it gives $P = 0.380$ day at $q = 0.40$ and 0.350 day at $q = 0.25$, against observed A- and W-type medians of 0.386 and 0.353 day, respectively. It fails, however, on the shape of the relation in two distinct ways. Its gradient is roughly 4 times too steep: Over $q = 0.15$–$0.85$, it spans 0.327–0.424 day against an observed span of 0.349–0.371 day. Further, because $P$ is fixed by $(q, M_1)$ alone, it predicts no period difference between the subtypes at fixed mass ratio, whereas the data show an A-type excess of 0.055 day at $q = 0.15$, falling to about 0.02 day above $q = 0.5$.

The second failure is the more informative, because an offset at fixed $q$ requires the subtypes to differ in something other than the mass ratio (Figure 5, right). The most direct candidate is the primary mass, which the same data determine. Once the observed $(q, f)$ are fixed, the primary's contact condition (Equation (3)) relates the separation to $M_1$ alone, $r_1(q, f)\,a = R_\odot M_1^{\xi}$; combining it with Kepler's third law and requiring the observed period to be reproduced yields $M_1$ for every system. The resulting medians are $1.47\,M_\odot$ for A-type and $1.38\,M_\odot$ for W-type systems, and since $P \propto M_1^{0.7}$ at fixed $q$, that 6.6% difference accounts for 0.015–0.019 day—enough to explain the offset near $q = 0.45$–$0.65$ but only about a third of it at $q = 0.15$–$0.25$. An additional structural difference between the subtypes is therefore required at low mass ratio. These masses come from the same $(q, f, P)$ data and are not an independent measurement; radial velocities are needed to test the suggestion.

### 6.3. The Origin of the Inflation Remains Unresolved

The inflation law derived in Section 4.2 and validated in Section 4.4 is now the most securely established result in this paper, and it poses a clear problem. The inflation is large—a factor of 1.6 in radius at the median, rising to 2.5 at $q \approx 0.08$—and its shape is not reproduced by the standard energy-transfer prescription with a Hayashi-like radius response, which fails whether the exponent is fitted ($R^2 = 0.32$) or fixed at the luminosity-ratio value of 4 ($-1.3$; Section 4.3). Several ingredients could be missing. The radius response of an irradiated, rapidly rotating star with a convective envelope need not follow $R \propto L^{1/2}$, and a shallower exponent would flatten the predicted curve; the transfer efficiency is unlikely to be constant and could depend on both $q$ and the contact depth; and the systems are not in thermal equilibrium, since mass transfer proceeds on a timescale that may be comparable to the thermal timescale of the secondary, so the radius is not the equilibrium radius at all. Distinguishing among these possibilities requires a proper thermal treatment, which is beyond the scope of this work.

One systematic is now quantified rather than merely acknowledged. Section 4.4 showed that the primaries of the cross-validation samples are about 7.5% larger than zero-age main-sequence stars of the same mass, which means the inflations we infer are lower limits. If the primaries of A-type systems are more evolved than those of W-type systems—as the mass and period evidence of Section 6.2 hints—then the bias is itself mass-ratio dependent, and part of the flattening of $\delta_2(q)$ at high $q$ could be an artifact of it. The steep rise at low $q$, where both subtypes are present and where the required inflation is largest, is much less vulnerable to this effect.

### 6.4. Caveats

Four qualifications bear on the interpretation above, and they do not all cut in the same direction.

The first concerns the classifier itself. The A/W label follows from the mass ratio and the temperature ratio, both of which are themselves outputs of the light-curve solution; automated classification schemes rest on the same information (G. Matijevič et al. 2012). It is least reliable exactly where the two subtypes most resemble each other: shallow contact at low mass ratio. If even a modest fraction of low-$q$ W-type systems are misclassified, the measured A-type fraction at low $q$ is biased—and it is that end of the distribution that carries the upturn discussed in Section 6.1, so the bias would act directly on the one feature that neither picture explains. The temperature ratio itself, as noted in Section 2.2, cannot serve as independent evidence in any of the tests above; its narrowness—median 0.98 for A type and 1.05 for W type—is a property of the light-curve solutions rather than a direct measurement of the surface temperature difference, since synthesis codes tend to return ratios close to unity for contact systems. Quantifying the classification bias requires forward modeling of the classification procedure, which we do not attempt here.

The second qualification is the selection function. The sample is restricted to $P < 0.5$ day, and because $P$ and $q$ are correlated, this cutoff interacts with the mass-ratio distribution; all statements about that distribution therefore apply to the short-period population only. The completeness as a function of $q$, $f$, and $P$ is established in Paper I. It matters here because the observed distribution peaks near $q \approx 0.15$ and falls toward $q \to 0$, and any incompleteness that preferentially removes low-$q$ systems would act in the same direction as the physical explanations considered in Section 6.1. We cannot separate the two with the present data.

The cutoff also bears on the subtype composition, in a direction we can state. A-type systems are the longer-period ones at fixed mass ratio (Section 6.2), so truncating at 0.5 day removes them preferentially: The A-type fraction in this sample rises from 17.2% below 0.30 day to 40.6% in the highest-period bin, $0.45 \leqslant P < 0.50$ day. The sample-wide 21.6% quoted in Section 2.2 is therefore a lower limit on the A-type fraction of the underlying population, and by how much depends on the high-$q$ region that the cutoff removes—the same region in which the classical and evolutionary readings of the dichotomy are hardest to tell apart.

The third concerns the physical assumptions entering the inversion. The thermal relaxation oscillation, which is the mechanism that sets the fill-out factor distribution (B. P. Flannery 1976), is not computed from first principles—its amplitude is taken from the observed scatter, so we describe the envelope of the $f$ distribution rather than predicting it. The mass–radius exponent $\xi$ is fixed rather than derived, and the primary is assumed to lie on the zero-age main sequence, an assumption that Section 4.4 has already shown to be wrong at the 7.5% level; both enter the inversion of Section 4.2 directly. The shape of $\delta_2(q)$ is insensitive to them: Repeating the whole inversion with $\xi$ between 0.7 and 0.9 moves the fitted exponent $\alpha$ by $\pm 0.15$–$0.16$ about the adopted value of 1.83—the size of its statistical error, (1.68 at $\xi = 0.7$ and 1.99 at $\xi = 0.9$). The normalization is not protected in the same way—the median inflation moves by 13% over that range—and the inferred primary-mass difference invoked in Section 6.2 inherits that sensitivity.

The fourth is a property of the input solutions rather than of our analysis of them. The mass ratios and fill-out factors we use are themselves the output of light-curve synthesis, and such solutions are subject to well-known degeneracies: Systems long taken to be contact binaries have on occasion turned out not to be (T. Pribulla & S. M. Rucinski 2008). The O'Connell effect, usually attributed to starspots, is not reproduced by standard contact-binary models and can bias the fitted $q$; the $q$–$f$–$i$ degeneracy means the fill-out factor is typically the least well constrained of the fitted parameters; and the two are not independent, since the same photometric distortion that shifts $q$ also shifts $f$. A systematic of this kind, correlated with subtype, would propagate into every result of Sections 3 and 4. Our internal checks bound the damage without eliminating it: The law of Section 4 reproduces the radius ratios of an independent absolute-parameter sample to within a few percent, which would be hard to achieve if the fill-out factors carried large random errors, but a systematic affecting both samples alike would leave that test untouched. This is the principal reason we report the subtype differences as measured facts about the catalog rather than as measurements of the underlying population.

## 7. Summary

We have analyzed the joint distribution of mass ratio and fill-out factor for 11,110 short-period contact binaries, and interpreted it with exact Roche geometry and the standard angular-momentum-loss framework.

The two photometric subtypes occupy systematically different regions of the $q$–$f$ plane. Their mass-ratio distributions differ at very high significance, with medians of 0.40 for A-type and 0.25 for W-type systems, whereas their fill-out distributions are nearly coincident. The variable that segregates the subtypes is therefore the mass ratio and not the contact depth: The A-type fraction rises generally from 13.5% to 47.9% across the mass-ratio range but shows no comparable trend with $f$. The fill-out difference is nonetheless real, and not an artifact of the differing mass-ratio composition of the two groups: Within every mass-ratio bin the A-type median fill-out factor exceeds the W-type value, at $p < 0.02$ for $0.1 < q \leqslant 0.7$.

Inverting the contact condition for each observed $(q, f)$ pair converts these distributions into a statement about the structure of the secondary, which under a zero-age main-sequence primary with $\xi = 0.8$ must be inflated by a factor whose median is 1.59, rising to 2.5 at $q \approx 0.08$ and tending to unity as $q \to 1$—the last a consistency requirement of the geometry rather than a result. We tested this law against 166 contact binaries with published absolute parameters, drawn from the compilations of S. Deb & H. P. Singh (2011) and K. Gazeas & K. Stepień (2008) and wholly independent of our sample, and after reversing the eclipse-convention labeling used in the first of them it reproduces the measured radius ratios to within a few percent in every mass-ratio bin. The same data show that contact-binary primaries are about 7.5% larger than zero-age main-sequence stars of the same mass, which propagates directly into our inference: The inflations we report are lower limits, correct in shape and low in normalization by roughly that factor. The law does not, however, agree with theory—a Hayashi-like radius response combined with a constant energy-transfer efficiency fits it with $R^2 = 0.32$—and we regard the origin of the inflation as an open problem.

The evolutionary reading of the dichotomy rests on angular momentum loss. Magnetic braking exceeds gravitational radiation by 1–2 orders of magnitude over this period range and so sets the pace of evolution, and the Darwin instability is reached at $q = 0.094$ almost independently of primary mass—coincident with the turnover of the observed distribution, and so a natural explanation for the absence of systems below $q \approx 0.1$. That coincidence is the strongest single argument for an evolutionary component to the A/W dichotomy, although it is a property of the two endpoints rather than a prediction of the path between them.

The contact geometry makes a second, parameter-free test in the period–mass-ratio plane. It reproduces the overall period offset between the subtypes but its gradient is roughly 4 times too steep. The residual offset at fixed mass ratio points to a difference between the subtypes beyond $q$, most plausibly in the primary mass, and should be tested with radial velocities.

The most direct extensions of this work are a forward model of the A/W classification procedure, which would quantify the classification bias that currently limits the evolutionary interpretation; a thermal treatment of the contact envelope that would predict the amplitude of the relaxation cycle rather than taking it from the data; and radial-velocity masses for a sample large enough to test whether A-type primaries are systematically more massive than W-type primaries at the same mass ratio.

## Acknowledgments

X.Z.L. acknowledges support from the Program for Innovative Research Team in Anqing Normal University, China, and from the Project Supported by the Specialized Research Fund for State Key Laboratory of Radio Astronomy and Technology (SDQZ-KF-A2616).

## Data Availability

The catalog of 11,110 short-period contact-binary light-curve solutions analyzed here is published as part of X.-Z. Li et al. (2024) and is available from the ApJS article and its associated machine-readable table. The two samples used for the cross-validation in Section 4.4 are from the published compilations of S. Deb & H. P. Singh (2011) and K. Gazeas & K. Stepień (2008); the latter is not archived in VizieR and was transcribed from the published tables, with every entry checked against the tabulated mass ratio. The derived data products of this work are provided as Data behind the Figures: the per-system inferred secondary inflations and their binned medians accompany Figure 3, the cross-validation quantities accompany Figure 4, the tabulated contact path and the binned medians accompany Figure 5, and the numerical Roche-geometry grid accompanies Figure A1. Each bundle contains the data files and a ReadMe that defines every column and its units.

*Software:* NumPy (C. R. Harris et al. 2020), SciPy (P. Virtanen et al. 2020), pandas (W. McKinney 2010), Matplotlib (J. D. Hunter 2007).

## Author Contributions

X.-Z.L. conceived the study, provided the catalog analyzed here, set the analysis strategy, and wrote the manuscript. M.F. built the AI-agent workflow used throughout the analysis and contributed to the statistical analysis and to the interpretation of the results. By “workflow,” we mean the supervised large language model assistant described in full in the “Use of Artificial Intelligence” section: the code that performs the Roche-geometry inversion, the statistical tests and the figure generation, and the drafting and reference-checking of the text, all under the authors’ direction and with every result checked by them. Both authors verified the numerical results, figures, and references, and approved the submitted manuscript.

## *Use of Artificial Intelligence*

In accordance with the AAS Journals guidelines on the use of AI and LLMs in manuscript preparation, we disclose the use of a large language model (LLM) assistant in preparing this manuscript. The scientific conception of the study, the data, and all scientific judgements are ours. The catalog analyzed here was assembled and published previously (X.-Z. Li et al. 2024); we set the analysis strategy and independently verified the results, including recomputing from scratch the period–mass-ratio comparison reported in Section 6.2.

The LLM assistant (DeepSeek V4.1 Flash, accessed through the Cherry Studio desktop application) was used between September 12 and 2026 October 22—during the preparation of the original manuscript and again during the revision — under our direct supervision, for four purposes: (i) writing, debugging and running the analysis code—the statistical tests of Section 3, the numerical Roche-geometry solver of Section 4, the cross-validation of Section 4.4, and the angular-momentum-loss and Darwin-limit calculations of Section 5—and generating Figures 1–A1 from it; (ii) drafting and editing the text; (iii) assembling candidate bibliographic references and checking them against CrossRef records, and transcribing the published tables used in the cross-validation of Section 4.4; and (iv) checking each of the referee’s points against the data, recomputing the affected statistics and tables, regenerating the figures, and preparing the point-by-point response and the Data-behind-the-Figure bundles.

Every numerical result, figure, and reference produced with this assistance was checked by us, and we take full responsibility for the accuracy and integrity of the content of this manuscript. The text of Sections 1–7 was drafted with this assistance; the observational results of Section 3, the inversion of Section 4, and the timescale and Darwin-limit calculations of Section 5 were computed with it and independently verified by us; and we have verified every reference individually against the published record.

## Appendix A1
## Notation

Every symbol used in this paper is defined where it first appears, and the definitions are tied to the relations that give them meaning. For convenience, we collect them in Table A1. Figure A1 shows the validation of the solver against Equation (2) and the resulting lobe radii, radius ratios, and critical potentials across the grid.

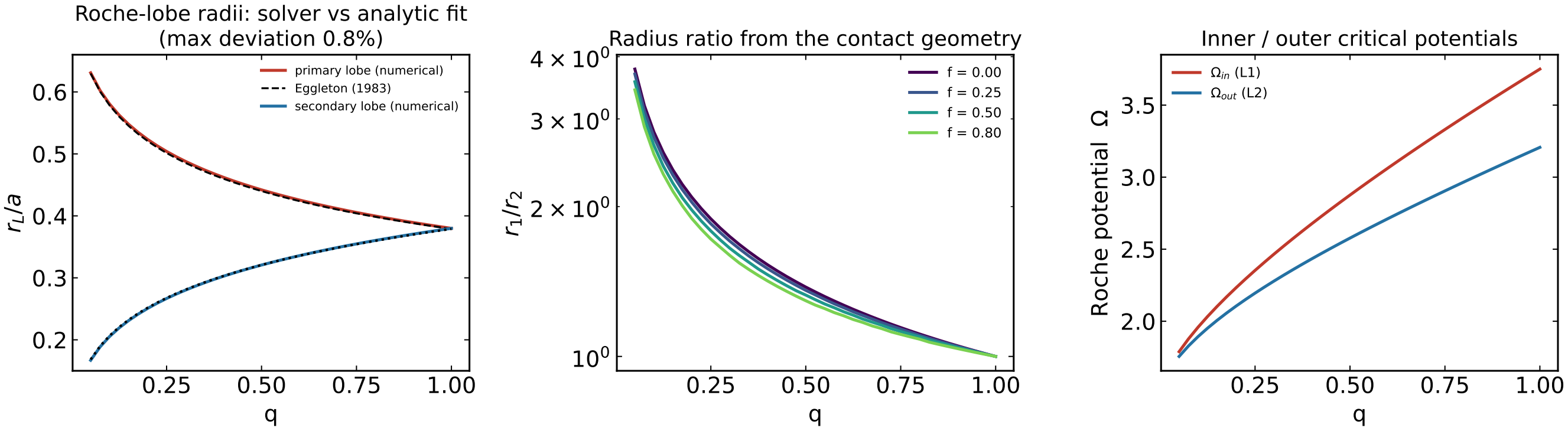

**Figure A1.** Validation of the exact numerical Roche solver. Left: Roche-lobe radii of the primary and secondary at $f \rightarrow 0$ from the numerical solver (solid lines) and from the analytic fitting formula of P. P. Eggleton (1983; dashed and dotted). Center: ratio $r_1/r_2$ of the lobe radii of the contact surface as a function of $q$ for four values of the fill-out factor. Right: inner and outer critical potentials as functions of $q$. The numerical Roche-lobe grid shown in this figure is available as Data behind the Figure.

(The data used to create this figure are available in the online article.)

**Table A1**
Notation Used throughout This Paper

| Symbol | Meaning |
| --- | --- |
| $q$ | Mass ratio, $q = M_2/M_1 \leqslant 1$, with $M_1$ the more massive component (Section 1) |
| $P$ | Orbital period, in days |
| $f$ | Fill-out factor, $f = (\Omega_{\rm in} - \Omega)/(\Omega_{\rm in} - \Omega_{\rm out})$, so that $f = 0$ is marginal contact and $f = 1$ the outer Lagrangian surface (Section 1) |
| $T_s/T_p$ | Ratio of secondary to primary surface temperature (Section 2.2) |
| A / W | Photometric subtype. A type: the more massive component is the hotter of the two. W type: the less massive component is the hotter (Sections 1 and 2.2) |
| $\xi$ | Exponent of the primary's mass–radius relation, $R_1 = R_\odot M_1^{\xi}$; adopted value $\xi = 0.8$ (Section 4.2) |
| $R_{\rm ZAMS}(M)$ | Zero-age main sequence radius at mass $M$, taken as $R_\odot M^{\xi}$ (Section 4.2) |
| $\delta_2$ | Secondary radius inflation, defined by Equation (3) |
| $1 + \delta_2$ | Factor by which the secondary radius exceeds $R_{\rm ZAMS}(M_2)$ (Equation (3)) |
| $q_{\rm Darwin}$ | Mass ratio at which the Darwin instability is reached (Equation (10)) |

## Appendix A2
## Numerical Roche Solver

Two features of the volume integration are easy to get wrong. First, the projection of the contact surface onto the $x$–$y$ plane is *not* the region $\{C < \Omega_c\}$, where $C = \frac{1+q}{2}(x^2 + y^2) - qx$ is the $z$-independent part of the potential: The centrifugal term causes $\Omega$ to grow again far from the binary, creating a second, disconnected component of $\{\Omega > \Omega_c\}$. Integrating over the naive projection overestimates the lobe volumes by 100%–600%. We therefore retain only the connected components of the equatorial cross section that contain the two stellar centers, identified with a connected-component labeling algorithm. Second, as $f \rightarrow 1$ the outer critical surface pinches at $L_2$ and the level $\Omega_c$ is crossed again at large $z$; capping the vertical integration at $z = 1a$ removes this leakage without affecting the physical solution.

The Roche potential of Equation (1) is evaluated on a grid in $(x, y)$ spanning the projection ellipse of the level surface, $0.5(1 + q)\rho^2 = \Omega_c + q^2/[2(1 + q)]$ centered on $x_c = q/(1 + q)$, where $\rho^2 = (x - x_c)^2 + y^2$. For each grid point, the vertical extent of the surface is found by bisection on $z \in [0, 1a]$ of the monotonic function $1/r_1 + q/r_2 - K$, where $K = \Omega_c - C(x, y)$. Grid points whose vertical column does not intersect the connected component of the surface containing a stellar center are excluded. Volumes are obtained by two-dimensional trapezoidal integration of $2z_{\rm max}(x, y)$, with the two lobes separated at $x = x_{L_1}$. A grid of $520 \times 520$ points with 60 bisection iterations gives lobe radii converged to better than $10^{-3}$ in $r_L/a$; the residual deviation from Equation (2) at $f \rightarrow 0$ (0.3%–0.8%) reflects the finite fill-out $f = 10^{-4}$ used for the comparison rather than the integration accuracy.

The Lagrange points are located by Brent root-finding on $\partial\Omega/\partial x = 0$ along the $x$-axis, using the closed forms $-1/x^2 + q/(1 - x)^2 + (1 + q)x - q$ for $0 < x < 1$ and $-1/x^2 - q/(x - 1)^2 + (1 + q)x - q$ for $x > 1$. For $q < 1$ the outer Lagrangian point $L_2$ lies behind the secondary.

## ORCID iDs

Xu-Zhi Li https://orcid.org/0000-0002-2783-2080